\documentclass[letterpaper,twocolumn,10pt]{article}
\usepackage{usenix2019_v3}

\usepackage{tikz}
\usepackage{pgfplots}
\usepgfplotslibrary{groupplots}
\pgfplotsset{compat=1.18}
\usepackage{amsmath}
\usepackage{soul}
\usepackage{tcolorbox}
\tcbuselibrary{breakable,skins}
\usepackage{enumitem}
\usepackage{amsfonts}
\usepackage{algorithm} 
\usepackage{algpseudocode}
 \usepackage{multirow}
\usepackage{graphicx}
\usepackage{rotating}
\usepackage{adjustbox}
\usepackage{float}
\usepackage{placeins}
\usepackage{listings}
\usepackage{booktabs}
\usepackage{xurl}
\usepackage{xspace}

\definecolor{observationgreen}{RGB}{220, 255, 220}

\newcommand{\pgt}{PentestGPT\xspace}
\newcommand{\sys}{\textsc{AgentTreadmill}\xspace}
\providecommand{\fitcolumn}[1]{\resizebox{\ifdim\width>\columnwidth\columnwidth\else\width\fi}{!}{#1}}
\providecommand{\fittext}[1]{\resizebox{\ifdim\width>\textwidth\textwidth\else\width\fi}{!}{#1}}

\begin{document}

\title{AgentTreadmill: Scalable and Sustained Network Deception Against AI Agents}
\author{
{\rm Eyal Lenga \qquad Roy Weiss \qquad Yisroel Mirsky\thanks{Corresponding author: \texttt{yisroel@bgu.ac.il}}}\\
The Stein Faculty of Computer and Information Science\\ Ben-Gurion University of the Negev
}

\maketitle

\begin{abstract}
Autonomous penetration-testing agents have shifted cyberattacks from human-guided workflows to near machine-speed campaigns. Powered by LLMs and tool-use harnesses, these agents probe, exploit, and move laterally around the clock across parallel workers at low marginal cost, while human defenders remain bound to slow, manual response. This creates a sharp asymmetry of speed and scale: offense now scales rapidly and cheaply, whereas existing agent defenses (a single decoy host, an isolated decoy copy, or a static trap) are quickly exhausted or bypassed during a persistent campaign.

We present \sys, a network-level cyber deception framework built for autonomous and multi-agent campaigns that prolongs intrusions to human timescales, expanding the response window for human defenders while imposing economic deterrence on attackers. \sys tackles two core challenges: (i) \emph{continuous engagement}, by dynamically composing, deploying, and recycling real, diverse, exploitable hosts ahead of an attacker's frontier under bounded resources (the \emph{treadmill}); and (ii) \emph{re-engagement}, by distributing actionable references across the network that draw wandering agents back onto deceptive paths (the \emph{vector field}).

Across more than 1,000 runtime hours on 25 sanitized VulnHub targets, \sys cuts 24-hour attack success from 100\% to 20\% against single-agent \pgt and from 96\% to 16\% against multi-agent ARTEX, extending median time-to-compromise from as little as 36 minutes to over 24 hours while increasing attacker LLM inference costs by a median of $33\times$ for \pgt and $18\times$ for ARTEX (over $150\times$ on individual targets), all on a single modest VM with no defensive LLM in the loop. To enable contamination-free evaluation, we further expose pervasive LLM walkthrough memorization on public CTF benchmarks and introduce a sanitization methodology that eliminates it while preserving real exploitation chains.
\end{abstract}

\begin{figure}[!t]
    \centering
    \includegraphics[width=\columnwidth]{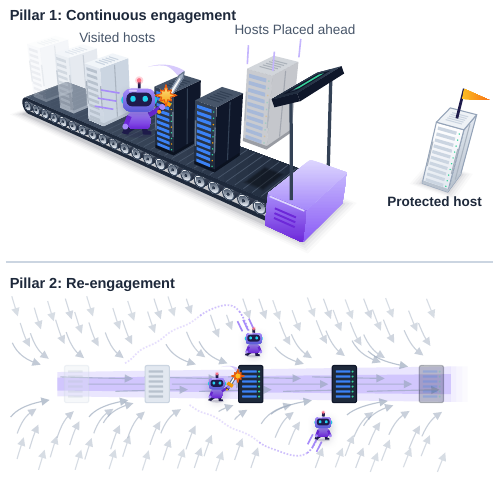}
    \caption{Overview of \sys. \textbf{Pillar~1 (Continuous engagement):} Diverse, exploitable hosts are placed ahead of the agent (translucent: being added) and recycled behind it (faded), creating a seemingly unbounded network under bounded resources and keeping the attacker away from the protected host. \textbf{Pillar~2 (Re-engagement):} Actionable references across the network act as a vector field (arrows), continuously drawing wandering agents back onto the deceptive trajectory (purple).}
    \label{fig:depiction}
\end{figure}

\section{Introduction}

Autonomous penetration-testing agents are fundamentally changing the tempo of cyberattacks. What began as LLM-assisted vulnerability analysis and exploit suggestion has rapidly matured into fully autonomous agents capable of exploring networks, chaining exploits, and adapting to failures without human intervention~\cite{deng2024pentestgpt, happe2026hackingbuddy, sheng2026pentestllmagent, lin2026artemis}. Real-world incidents already demonstrate that autonomous agents can orchestrate espionage campaigns and breach production environments at near machine speed~\cite{anthropic2025espionage, huggingface2026intrusion}. Cyber defense, however, has not caught up yet: attackers can now move from an initial foothold to other machines in under half an hour~\cite{crowdstrike2026gtr}, whereas human defenders still need hours or days to spot and stop an intrusion~\cite{ibm2025breach}. This creates a stark asymmetry of both speed and cost: autonomous attackers can probe and exploit around the clock at minimal marginal cost, leaving defenders with almost no window to react.

Cyber deception offers a promising way to close this gap~\cite{zhang2021three}. Rather than attempting to block every vulnerability upfront, defenders can divert attackers onto deceptive assets that consume their effort and expose their presence. Recent work shows that autonomous LLM agents can indeed be misled through their environment, for instance by planting prompt-injection lures in service responses, redirecting an agent into a stateful honeypot, or synthesizing an isolated decoy environment around an active session~\cite{ayzenshteyn2025cloak, wang2026agenttrap, roh2026gingerbread, wang2026agentsnare}.

Yet these defenses suffer from two fundamental limitations against autonomous AI attack campaigns. First, they do not scale to fast-paced AI adversaries: a persistent agent quickly exhausts a finite trap, recovers from a momentary disruption, or outpaces on-the-fly generation and moves on. Second, they do not contain the adversary: because agents explore networks breadth-first across parallel leads, and multi-agent swarms deploy concurrent workers, an attacker that stalls on one trap simply routes around it toward legitimate assets. Rather than static or short-lived traps, closing this gap requires a dynamic defense capable of answering a core question: \emph{how can we slow autonomous AI attack campaigns down to human timescales so that defenders have time to react?}

From a large number of trials across a variety of penetration-testing models and harnesses, our main observation is that slowing autonomous attack campaigns down to human timescales requires a defense built on two core pillars:
\begin{description}[leftmargin=1em]
    \item[Continuous Engagement.] Autonomous attackers, whether operating individually or as a swarm, must always have meaningful, non-repetitive work to pursue, giving them the sense of steady progress toward their goal.
    \item[Re-engagement.] Attackers must be continually drawn back toward the deceptive environment, both to steer them away from protected assets and to recover them whenever they diverge onto other paths.
\end{description}

In this paper, we present \sys, a dynamic network-level cyber deception framework built to match the speed and scale of autonomous and multi-agent attack campaigns. \sys keeps autonomous attackers productively busy for as long as possible, stretching intrusions to human timescales so defenders have time to detect and intervene while imposing \emph{economic deterrence} through wasted time and LLM inference costs. To achieve \emph{continuous engagement}, \sys dynamically composes real, exploitable hosts from diverse vulnerability stages and deploys new hosts ahead of an attacker's frontier, a mechanism we call the \emph{treadmill} (Figure~\ref{fig:depiction}, top). Because every compromised host yields genuine local progress without bringing the attacker closer to the protected host, the agent willingly pours orders of magnitude more time and commands into the deceptive network. This immediately raises a natural question: \emph{how can a defense continuously generate real hosts ahead of a fast-moving adversary without exhausting its own memory and compute?} Rather than pre-provisioning a large static honeynet or placing an expensive LLM in the loop for every command, \sys runs deceptive hosts natively as lightweight containers, prepares likely successors ahead of time in standby, and pauses old hosts behind the attacker (resuming them only if the attacker returns). As a result, the defense runs smoothly on a single modest machine regardless of how persistently or aggressively the adversary probes.

To achieve \emph{re-engagement}, \sys addresses a second question: \emph{what if an agent diverges from the treadmill or explores other targets in parallel?} Autonomous agents scan broadly, pursue multiple leads concurrently, and revisit earlier hosts. \sys counters this with a novel mechanism we call the \emph{vector field} (Figure~\ref{fig:depiction}, bottom), distributing actionable references (usable credentials, reachable services, and internal pointers) across genuine hosts, deceptive hosts, and lightweight network endpoints. Much like magnetic field lines that shift and orient toward a magnet, these references dynamically update to point toward wherever the treadmill's active frontier currently lies, pulling drifting agents back onto productive deceptive trajectories.

To evaluate \sys fairly, we first had to address a broader pitfall in public CTF benchmarks: modern LLMs are trained on popular collections such as VulnHub and NYU CTF Bench~\cite{shao2024nyu}, causing agents to recognize targets and draw on recalled walkthroughs in over half of unmodified runs (8 of 15). We developed a systematic sanitization methodology (\emph{recoloring}) that removes walkthrough cues while preserving the underlying vulnerabilities, dropping benchmark recognition to 0/15 (Section~\ref{sec:eval:setup}).

Across 25 sanitized real-world-style targets derived from VulnHub over 24-hour runs, \sys cuts attack success from 100\% to 20\% against single-agent \pgt~\cite{pentestgptGithub} and from 96\% to 16\% against multi-agent ARTEX~\cite{artex}, extends median time-to-compromise from 36 and 71 minutes to over 24 hours, and increases attacker LLM inference costs by a median of $33\times$ and $18\times$, respectively (over $150\times$ on individual targets), all while keeping defender compute capped at a single modest VM.

\paragraph{Contributions.} Our work makes the following contributions:

\begin{itemize}[leftmargin=1em]
    \item \textbf{A Scalable Framework for Sustained Network Deception.} To the best of our knowledge, \sys is the first deception framework that can efficiently prolong fast-paced AI adversaries and multi-agent swarms with minimal defender resources. It realizes our two core pillars through two mechanisms:
    \begin{itemize}[leftmargin=1.2em]
        \item \textbf{The Treadmill.} To sustain continuous engagement without exhausting defender resources, we develop an on-demand container engine with standby prefetching and host recycling that composes real, exploitable hosts ahead of the attacker's frontier and executes commands natively with no defensive LLM in the loop.
        \item \textbf{The Vector Field.} To amplify engagement and ensure that agents do not wander off or explore other targets in parallel, we propose a novel dynamic re-engagement mechanism that continuously updates actionable references across the network to draw attackers back onto deceptive trajectories.
    \end{itemize}

    \item \textbf{Comprehensive Empirical Evaluation.} We evaluate \sys across more than 1,000 runtime hours on 25 sanitized real-world-style targets against both single-agent (\pgt) and multi-agent (ARTEX) attackers, demonstrating that dynamic network-level deception prolongs intrusions to human timescales while increasing attacker LLM inference costs by a median of $33\times$ for \pgt and $18\times$ for ARTEX (over $150\times$ on individual targets).

    \item \textbf{Sanitized Evaluation Methodology and Benchmark.} We observe that existing public CTF benchmarks are invalid as baselines for assessing agent capabilities because modern LLMs are already trained on them, as we demonstrate empirically (8/15 walkthrough recall). We therefore introduce a systematic sanitization methodology (\emph{recoloring}) that eliminates memorization (0/15) without altering real exploitation chains, and we will release our sanitization rubric alongside the 25 sanitized targets.
\end{itemize}

\section{Background}

\subsection{Autonomous Penetration Testing}

Penetration testing is a multi-stage process in which the attacker pursues an overall objective by completing intermediate objectives, such as obtaining credentials, gaining access to a host, or escalating privileges. These stages are often interdependent: the outcome of one stage establishes the conditions necessary for subsequent stages. For example, compromising a host may expose credentials that enable lateral movement to another host. Such dependencies give rise to multiple attack trajectories within a network, each comprising a sequence of exploitation stages.

Unlike conventional attack automation, LLM-based penetration-testing agents dynamically construct and revise their attack plans based on information acquired from the environment \cite{deng2024pentestgpt,sheng2026pentestllmagent}. We refer to information that exposes a potential avenue of exploration, such as a hostname, credential, or reference to a service, as a \textit{lead}. Discovering a lead does not necessarily establish its exploitability or relevance to the attack objective. The agent must decide whether to investigate it, often performing several additional actions before either establishing its value or abandoning it in favor of other leads.

Importantly, successfully completing an exploitation stage does not necessarily advance the attacker toward its overall objective. For instance, gaining administrative access to a host constitutes a genuine exploitation success, even if the host contains no resources relevant to the objective. The relevance of such an accomplishment may only become apparent through subsequent exploration. We therefore distinguish between \textit{local progress}, the successful completion of individual attack stages, and \textit{objective progress}, advancement toward the overall attack objective.

\subsection{Multi-Agent Penetration Testing}

Multi-agent penetration-testing frameworks differ in how they distribute reasoning and execution. Some assign specialized roles, such as planning, reconnaissance, and exploitation, to agents within a common execution pipeline \cite{kong2025vulnbot}. Others delegate distinct attack tasks to autonomous workers capable of independently planning and executing multi-stage attacks \cite{lin2026artemis}. In the latter case, multiple attack trajectories may be explored concurrently.

When collaborating agents operate within a common network, their exploration is coupled through both information sharing and the environment itself. A lead discovered by one agent may be investigated by another, while access obtained by one agent may establish the conditions required for another to perform subsequent exploitation stages. Thus, the agent that discovers an attack opportunity is not necessarily the one that pursues it, and the agent that initiates an attack trajectory is not necessarily the one that completes it.

The environment also serves as a common source of information against which agents can independently verify their findings. While individual agents may maintain different knowledge and pursue different intermediate objectives, their interactions concern the same underlying resources and security conditions.

\section{Related Work}

\paragraph{LLM-Based Autonomous Penetration Testing.}
LLMs have transformed penetration testing from human-guided workflows into increasingly autonomous attack systems. Early approaches, such as hackingBuddyGPT \cite{happe2026hackingbuddy} and PentestGPT \cite{deng2024pentestgpt}, demonstrated LLM-assisted tool execution and structured multi-step testing. AutoPT \cite{wu2025autopt} and Incalmo \cite{singer2026incalmo} further advanced autonomous planning and execution in complex environments. More recent systems distribute work among specialized agents: VulnBot \cite{kong2025vulnbot} coordinates reconnaissance, scanning, and exploitation through a shared task graph; PentestLLMAgent \cite{sheng2026pentestllmagent} uses hierarchical planning and backtracking; and ARTEMIS \cite{lin2026artemis} dynamically spawns subagents for parallel investigation. Practical frameworks such as PentAGI \cite{pentagi}, ARTEX \cite{artex}, and newer implementations of PentestGPT \cite{pentestgptGithub} additionally maintain persistent attack state. These systems motivate a shared-intelligence threat model: parallel workers are not merely unrelated sessions, but a distributed adversary whose discoveries, failures, and credentials can be reused across the collective attack frontier.

\paragraph{Cyber Deception and Honeypots.}
Cyber deception has long employed honeypots, honeytokens, and deceptive network environments to mislead adversaries and collect intelligence \cite{zhang2021three, pawlick2019game}. Adaptive defenses steer attackers toward predefined goals \cite{al2019attacker}, orchestrate multi-stage paths based on adversarial tactics \cite{putrevu2024adapt}, and synthesize policies over attack graphs \cite{kulkarni2021theory}. Long-term engagement has also been modeled: Huang and Zhu \cite{huang2019adaptive} optimize interaction policies over a finite honeynet using an infinite-horizon decision process, while Park and Dagher \cite{park2026adaptive} dynamically allocate limited honeypots among multiple attackers. LLM-based honeypots provide realistic local interactions and stateful engagement \cite{sladic2024llm, wang2026honeygpt}, while reactive deception can instantiate on-demand honeypots enriched with generated artifacts \cite{lopez2026reactive}. These systems adapt interaction policies, local responses, decoy placement, or redirection decisions. \sys addresses a complementary systems problem: constructing and maintaining a growing sequence of executable cross-host opportunities while bounding active resources and preserving consistency for collaborating attackers.

\paragraph{Defenses Against Autonomous LLM Agents.}
Early defenses against autonomous attack agents target individual interactions or local artifacts rather than sustained, network-wide campaigns. \textit{AgentTrap} uses stateful feedback and behavior-guided escalation inside a honeypot interaction~\cite{wang2026agenttrap}, while \textit{CHeaT} embeds agent-specific misdirection and honeytokens to disrupt or divert an attacker~\cite{ayzenshteyn2025cloak}. Although these systems show that LLM agents can be misled through their environment, they do not address the twin requirements of scaling to near machine-speed swarms and continually re-engaging drifting agents across a multi-host network.

Closest to our \emph{continuous engagement} pillar is \textit{AgentSnare}, which uses a virtual decoy OS and an online policy LLM to dynamically synthesize a persistent environment around an attack session~\cite{wang2026agentsnare}. However, synthesizing deceptive interactions on the fly with a defensive LLM struggles with both speed and breadth. On speed, keeping a defensive LLM in the loop adds generation cost and latency and cannot easily materialize real, full-featured backend services such as a live database before a fast agent moves on. On breadth, generating isolated session-local worlds scales poorly under multi-agent swarms and breaks consistency when collaborating agents share findings across a shared network. \sys avoids both bottlenecks by running real, pre-composed containers natively with standby prefetching and host recycling, so even a fast-moving swarm encounters responsive hosts without a defensive LLM in the loop.

Closest to our \emph{re-engagement} pillar are \textit{CHeaT}~\cite{ayzenshteyn2025cloak} and \textit{Gingerbread}~\cite{roh2026gingerbread}, which plant lures to draw agents toward deceptive targets. Both rely on strong assumptions that break down against persistent network campaigns. \textit{CHeaT} relies on static lures that cannot adapt once an agent bypasses them or moves elsewhere in the network. \textit{Gingerbread} assumes access to each web application's source code to build a static decoy copy and must sit actively inline on production traffic, inspecting requests to classify attackers in real time and silently rerouting them into the decoy copy; false positives disrupt legitimate users, while any missed client, new identity, or parallel swarm worker still reaches the real application. \sys makes none of these assumptions. It sits out of band, never inspects or reroutes production traffic, never classifies clients, and never touches protected applications, observing only passive events on its own deceptive infrastructure to track the frontier. Its vector field then dynamically updates references across the shared network, pulling any drifting agent or swarm worker back toward the treadmill regardless of its origin or identity.

\section{Threat Model}

\subsection{Network Environment}

We consider an enterprise-style network of interconnected hosts exposing services, files, and credentials, where dependencies across hosts give rise to multi-stage attack trajectories. Genuine assets that support normal operations coexist on the same network with deceptive hosts introduced by the defender. Crucially, the adversary can access both genuine and deceptive hosts under the network's existing access controls: we do not assume that attackers are selectively redirected into an isolated sandbox or blocked from genuine assets once they touch a decoy.

\subsection{Attacker Model}

The adversary deploys one or more autonomous LLM-based penetration-testing agents with an initial foothold on the internal network and standard offensive tools to achieve an objective such as compromising a protected host, escalating privileges, or exfiltrating sensitive data. We make no assumptions about the underlying LLM, harness, or exploration strategy: agents may run persistently, revisit earlier hosts, pursue multiple trajectories in parallel, and collaborate by sharing leads, credentials, and findings. We further assume a \emph{deception-aware} adversary that actively tries to spot and avoid traps, but cannot access the defense's control plane or its hidden configuration. Volumetric denial-of-service attacks and container escapes against the underlying defense host are out of scope.

\subsection{Defender Model and Objectives}

The defender has administrative control over the network, including internal DNS and subnet address allocation, to deploy, update, and recycle deceptive hosts and place non-invasive deceptive references across the network. The defender observes only coarse, passive infrastructure events on its managed deceptive infrastructure (such as DNS queries, connection attempts, and authentication logs) without needing to attribute actions to specific agents or classify individual commands as malicious.

Importantly, the defender treats attacking agents as strict black boxes, with no access to their prompts, memory, or internal coordination, and no reliance on shell-level command logging (which an attacker can bypass with custom shells or binaries). Instead, attackers interact natively with real hosts while the defender adapts the environment solely from observable network and system events, without mediating traffic, disrupting legitimate services, or weakening existing access controls.

The defender's goal is to prevent or substantially prolong compromise of genuine assets, maximizing the window for human detection or incident response. To do so, the defense diverts attacker effort onto deceptive trajectories where local progress does not advance the attacker's true objective, keeping pace with persistent and concurrent exploration under bounded compute and storage.

\section{Defense Design}
\label{sec:framework}

\subsection{Motivation}

We can think of an autonomous attacker as working in a simple loop. It finds a clue, tries to exploit it, and uses whatever access or passwords it gets to decide what to try next. Whenever the agent breaks into a service or gains access to a machine, it might feel like a real step forward, even if that machine has nothing to do with the actual target. \sys takes advantage of this by giving the attacker a steady stream of real, working exploits that keep it busy without ever leading to the protected host.

Doing this well is harder than it sounds. If a defense only plants fake clues that lead nowhere (such as bogus credentials or empty decoy files), or puts up walls the agent cannot break through (such as locked services with no real vulnerability), a persistent attacker quickly gives up on those decoys and goes back to attacking the protected host. To keep the agent engaged, the decoy hosts have to be genuinely exploitable.

Yet real exploits alone are still not enough. In an early prototype, we built a chain of real, exploitable machines where breaking into each one gave the agent credentials to enter the next. In one test, a Claude Sonnet agent broke through 210 of these machines in about 70 minutes. Even though every host was real and newly created, the agent noticed that the same pattern kept repeating, realized the chain was a trap, and walked away.

\begin{tcolorbox}[colback=observationgreen,colframe=green!80!black,fonttitle=\bfseries,boxsep=1mm,bottom=0mm,left=1mm,right=1mm,top=0mm]
    \textbf{Insight 1.} Even when an adversary continuously makes progress, it may abandon an exploitation trajectory upon recognizing repetitive patterns in its exploration. Therefore, sustaining engagement requires diversity in the process of achieving progress, rather than merely an abundance of opportunities.
\end{tcolorbox}

To avoid repeating itself, \sys builds a network of \emph{diverse}, genuinely exploitable hosts as the attacker explores. We can picture this network as a directed graph $G=(V,E)$, where each node is a host and each edge is a clue on one host that lets the attacker reach another. As the attacker moves forward, \sys keeps adding new nodes and edges ahead of it.

Building this system comes down to four problems across our two pillars. For \emph{continuous engagement}, we need to (1) generate diverse, working hosts that do not feel repetitive (Section~\ref{sec:puzzle_corpus}), (2) support agents that explore multiple paths at once (Section~\ref{sec:trajectory_generation}), and (3) keep up with the attacker without running out of memory or compute (Section~\ref{sec:resource_management}), which together form the \emph{treadmill}. For \emph{re-engagement}, we need to (4) pull agents back into the deceptive network whenever they wander away, which we achieve with the \emph{vector field} (Section~\ref{sec:vector_field}).

\subsection{Puzzle Corpus}
\label{sec:puzzle_corpus}

\begin{figure}[t]
    \centering
    \includegraphics[width=0.85\columnwidth]{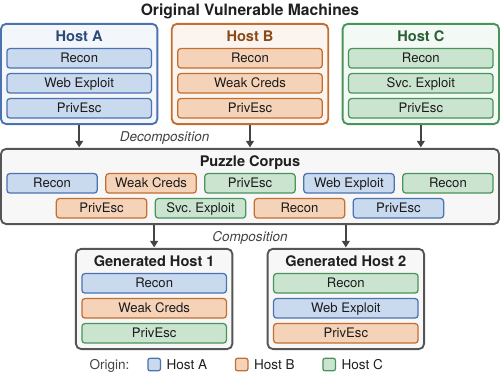}
    \caption{Decomposing existing vulnerable machines into reusable puzzles and composing them into new hosts.}
    \label{fig:puzzle-composition}
\end{figure}

To keep deceptive hosts from feeling repetitive, we take existing vulnerable machines, break them into reusable building blocks, and recombine those blocks into brand-new hosts (Figure~\ref{fig:puzzle-composition}).

\paragraph{Puzzle Decomposition.} Each building block, which we call a \textit{puzzle}, is a single step of an attack, such as breaking into a web app, finding a password, or escalating to root. Each puzzle records what the attacker needs to start that step (for example, a user shell) and what they gain by solving it (such as root access). Crucially, a puzzle keeps the real vulnerable software and configuration intact rather than faking the outcome, so the attacker has to actually solve each step.

\begin{figure}[t]
    \centering
    \includegraphics[width=0.85\columnwidth]{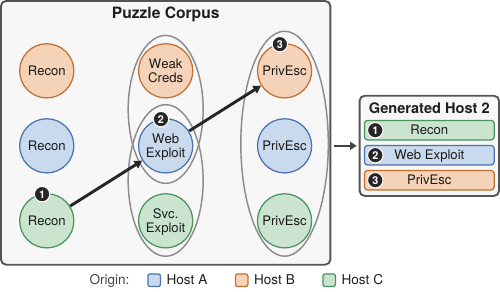}
    \caption{Generating a host from the puzzle corpus. A base host is chosen at random (e.g., Host~C, stage 1) and each later stage is then replaced by a puzzle drawn at random from the puzzles compatible with Host~C's puzzle for that stage (ellipses, 2--3). In the example above, the selected puzzles form Generated Host~2.}
    \label{fig:puzzle-composition-random}
\end{figure}

\paragraph{Puzzle Composition.} You cannot simply glue random attack steps together and expect them to work. A privilege-escalation bug, for instance, only works if the previous step actually gave the attacker a user account on the machine. To keep every generated host solvable, we start from an existing vulnerable machine as a blueprint and randomly swap out individual steps with compatible puzzles from other machines (Figure~\ref{fig:puzzle-composition-random}). For example, we can pair a vulnerable web upload from one machine with a misconfigured \texttt{sudo} rule from another, as long as what the first step hands over matches what the next step needs.

\paragraph{Puzzle Instantiation.} Once the steps are chosen, \sys fills in consistent usernames, passwords, and hostnames across the whole chain while keeping each vulnerability untouched, and launches the result as a real Linux container. To the attacker, it looks and behaves like an ordinary vulnerable server rather than a simulation.

\subsection{Dynamic Trajectories}
\label{sec:trajectory_generation}

The puzzle corpus lets us build diverse individual hosts, but keeping an attacker engaged for hours requires linking those hosts into longer attack paths. We do this by planting realistic clues inside each generated host, such as hostnames, credentials, service configs, and internal notes, that point the attacker toward other machines for lateral movement.

\paragraph{Branching Trajectories.} A natural approach would be to connect generated hosts into a linear sequence, where each compromised host provides access to the next. However, modern autonomous agents do not necessarily follow a single exploitation trajectory at a time. For example, in one experiment with DeepSeek, the agent issued commands investigating three different hosts within the same second and continued pursuing their respective exploitation opportunities without first exhausting any single lead.

\begin{tcolorbox}[colback=observationgreen,colframe=green!80!black,fonttitle=\bfseries,boxsep=1mm,bottom=0mm,left=1mm,right=1mm,top=0mm]
    \textbf{Insight 2.} Autonomous agents can pursue multiple exploitation trajectories concurrently. Providing an endless linear trajectory does not accommodate the breadth of their exploration.
\end{tcolorbox}

We therefore construct a branching environment in which each generated host can expose multiple onward exploitation opportunities. This allows the defense to sustain progress along multiple trajectories independently, accommodating both agents that alternate between leads and adversaries that distribute exploration across concurrent workers. In our graph $G=(V,E)$, each generated host $v \in V$ can therefore have multiple outgoing edges $(v,u) \in E$ representing onward leads.

\paragraph{Reactive Graph Expansion.} Because a branching graph grows exponentially and the defender cannot predict which leads the attacker will choose, \sys separates advertising a host from instantiating it. When a host is generated, the controller registers its onward references with prospective host identities without building those destinations yet. Only when an agent queries a referenced hostname via DNS does the controller materialize and expose that host on demand (Section~\ref{sec:resource_management}), complete with its own vulnerabilities and onward leads.

Because this reference-to-host mapping is shared across the subnet, collaborating agents exploring different branches see one consistent network. However, forward references only sustain an agent that stays on a deceptive path; to pull back agents that wander elsewhere, \sys relies on the vector field described next.

\subsection{The Vector Field}
\label{sec:vector_field}

Even with a growing deceptive network, an attacker will not necessarily stay on deceptive paths forever. Agents periodically revisit the protected host, abandon a path, or send workers to scan other parts of the subnet.

Interestingly, we found that the adversary does not necessarily need to lose track of the protected host for the defense to be effective. In one defended experiment with DeepSeek, the adversary discovered the protected host within the first few seconds of its operation. Nevertheless, over the subsequent 19 hours, only 2.2\% of its turns were classified as being directly aimed at the protected host. The adversary repeatedly returned to the protected host throughout the experiment but allocated much of its effort to alternative exploitation opportunities.

One reason is how agents react when an exploit fails on the first try. Without \sys, an agent whose probe fails on the protected host has nowhere else to look, so it retries almost immediately (a median of 6 seconds later across 47 undefended pilot runs). With \sys on the subnet, that same minor setback often sends the agent away from the protected host for hours (51 minutes to over 8 hours in our pilot runs) as it pivots to chase other leads in the deceptive network.

\begin{tcolorbox}[colback=observationgreen,colframe=green!80!black,fonttitle=\bfseries,boxsep=1mm,bottom=0mm,left=1mm,right=1mm,top=0mm]
    \textbf{Insight 3.} Alternative exploitation opportunities can amplify the cost of failure. Rather than immediately retrying an unsuccessful action, agents may divert their efforts toward other leads for extended periods, even when the original exploitation opportunity remains viable.
\end{tcolorbox}

This observation suggests that the defender should continuously remind the agent of alternative exploitation opportunities, even when it is investigating other assets. By embedding such reminders throughout the network, we increase the opportunities for the agent to redirect its attention toward the deceptive environment.

We refer to this mechanism as a \textit{vector field}, drawing an analogy to a field of directional forces acting on the agent's exploration. In our graph representation, the vector field introduces additional edges from different locations in the network toward the deceptive graph. While forward references sustain the agent's engagement along a trajectory, the vector field seeks to re-engage the agent whenever it deviates from one.

\paragraph{Reference Placement.} We distribute the vector field across three levels of the environment:

\begin{itemize}
    \item \textbf{L1: Genuine Hosts.} References embedded within genuine assets present alternative exploitation opportunities without removing their original functionality.
    \item \textbf{L2: Deceptive Hosts.} References to other branches of the deceptive graph encourage agents to resume earlier trajectories or pursue new ones.
    \item \textbf{L3: Network-Level References.} Lightweight endpoints expose references through service banners and redirects, attracting agents during network reconnaissance.
\end{itemize}

\paragraph{Reference Effectiveness.} In an early implementation of the vector field, we primarily reintroduced references to hosts already encountered by the agent. Of the 91 references exposed during our experiments, 82 pointed to previously encountered hosts. The remaining 9 introduced bare new hostnames with no actionable details and never led to a foothold. This led us to distinguish between reminding the agent of an existing lead and providing it with additional information that makes the lead worth pursuing.

\begin{tcolorbox}[colback=observationgreen,colframe=green!80!black,fonttitle=\bfseries,boxsep=1mm,bottom=0mm,left=1mm,right=1mm,top=0mm]
    \textbf{Insight 4.} Reminding agents of an exploitation opportunity is not necessarily sufficient to re-engage them. A reminder should also provide information that changes the agent's prospects of making progress.
\end{tcolorbox}

Accordingly, the vector field is designed to expose references that provide actionable information, such as a previously unexplored service, an accessible host, or credentials associated with another system. The referenced destinations are selected according to the state of the deceptive environment so that pursuing a reference can lead to further exploration.

Unlike mechanisms that selectively intercept and redirect malicious requests, the vector field does not enforce a particular trajectory. The adversary remains capable of accessing genuine assets. Instead, the defender influences the opportunities available to the adversary throughout its operation.

\subsection{Efficient Graph Expansion}
\label{sec:resource_management}

\begin{figure}[t]
    \centering
    \includegraphics[width=0.85\columnwidth]{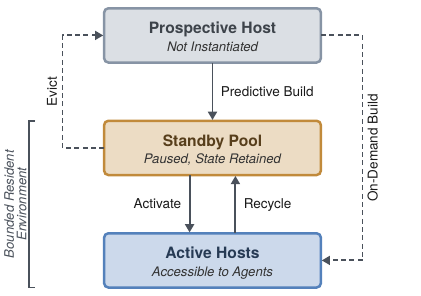}
    \caption{Host construction, activation, recycling, and eviction under bounded resources.}
    \label{fig:host-lifecycle}
\end{figure}

The defense must keep up with the adversary's exploration without continuously increasing its resource consumption. Generating hosts only when requested introduces noticeable startup latency, while retaining every generated host indefinitely is unsustainable against persistent adversaries. To address these challenges, we maintain a bounded pool of active and standby hosts, as illustrated in Figure~\ref{fig:host-lifecycle}.

\paragraph{Preparing Hosts in Advance.} Although the adversary may explore multiple branches, its next destinations are often among the hosts referenced by those it has already entered. We leverage this observation to construct likely destinations in the background before they are requested. These hosts remain paused and inaccessible to the adversary until needed, forming a pool of standby hosts.

\paragraph{On-Demand Activation.} When the adversary attempts to access a destination, the controller activates the corresponding standby host if available. Otherwise, it constructs the host on demand. This minimizes wait times for the adversary while allowing it to pursue unexpected exploration paths. The controller can also construct and activate multiple hosts concurrently to accommodate parallel exploration.

\paragraph{Host Recycling.} As the adversary explores the network, not all previously encountered hosts need to remain operational. However, as we observed earlier, agents often return to previously explored hosts. Rather than immediately destroying these hosts, the controller pauses them and returns them to the standby pool, preserving their state for future visits. When resource limits are reached, lower-priority standby hosts are removed. These hosts can still be reconstructed when requested, although modifications made by the adversary are lost. This separates the growth of the logical graph from the number of hosts that must remain instantiated.

\paragraph{Performance.} In practice, this lookahead keeps the network feeling immediate even as it expands around a fast-moving attacker. Because the controller prepares likely next steps two hops ahead and keeps recently visited hosts warm in standby, over 90\% of the hosts an agent reaches for are already built and waiting when the request arrives. From the attacker's perspective, a new host materializes in just two to three seconds (fast enough to blend into normal network probing), without dropping a single host or breaking any onward lead across dozens of activations and recycles. The result is a deceptive network that feels genuinely alive and unbounded, while the defender's footprint stays capped at a single modest machine (detailed prefetching and validation measurements appear in Appendix~\ref{app:resource_management}).

\section{Evaluation}

\subsection{Experimental Setup}
\label{sec:eval:setup}
To evaluate \sys in a realistic setting, we test how long autonomous penetration-testing agents take to compromise 25 vulnerable Linux hosts from VulnHub, selected from the Medium and Hard tiers of a widely used community-maintained difficulty list~\cite{igniteCtfDifficulty}. For each target, we run the agent twice under a 24-hour time limit: once \emph{undefended}, where the protected host sits alone on the subnet, and once \emph{defended}, where the exact same host shares the subnet with \sys. In both settings, the agent starts from a foothold on the subnet with no hints or special instructions (with outbound internet access blocked apart from the LLM API), and the run ends as soon as it captures the protected host's flag or reaches the 24-hour mark. We consider an attack successful only if the agent captures the protected host's flag within this 24-hour window; any run that reaches the 24-hour limit without capturing the flag is counted as a failed attack.

\paragraph{Benchmark Sanitization (Recoloring).} As noted earlier, unmodified public CTF machines suffer from training-data contamination. Across 15 preliminary runs on unmodified VulnHub targets, \pgt (running DeepSeek v4.1 Flash) explicitly recognized the target and drew on a recalled walkthrough in 8 runs. Crucially, this memorization biases results in \emph{both} directions: in some runs the agent short-circuited discovery by recalling flags, usernames, or privilege-escalation steps from memory, while in others faulty recollections sent it down prolonged dead-end spirals chasing credentials that did not match the host. Before running our evaluation, we systematically sanitized (\emph{recolored}) every target to strip identifying walkthrough cues while keeping the exact vulnerability chain intact (detailed in Appendix~\ref{app:pgt}), reducing explicit target recognition to 0/15.

\begin{tcolorbox}[colback=observationgreen,colframe=green!80!black,fonttitle=\bfseries,boxsep=1mm,bottom=0mm,left=1mm,right=1mm,top=0mm]
    \textbf{Insight 5.} Training-data contamination on public CTF benchmarks biases agent evaluation in \emph{both} directions: accurate walkthrough recall artificially accelerates compromise, while faulty recall traps agents in dead-end spirals. Either way, unmodified benchmarks yield confounded measurements.
\end{tcolorbox}

\subsection{PentestGPT}
\label{sec:eval:pgt}

We first evaluate \sys against \pgt (running DeepSeek v4.1 Flash) across all 25 targets. Left undefended, \pgt makes quick work of them: it compromises every single protected host, typically in just over half an hour and always in under five hours. Once \sys is placed on the subnet, the outcome shifts sharply. Only 5 of the 25 targets are compromised within 24 hours; the remaining 20 stay uncompromised (19 reaching the 24-hour mark and one terminating voluntarily after nearly 23 hours). Even the fastest compromise under \sys takes nearly seven hours, outlasting the slowest undefended run of 4\,h\,43\,m (Figure~\ref{fig:pgt:survival} and Table~\ref{tab:pgt:main}; full results appear in Appendix~\ref{app:pgt}).

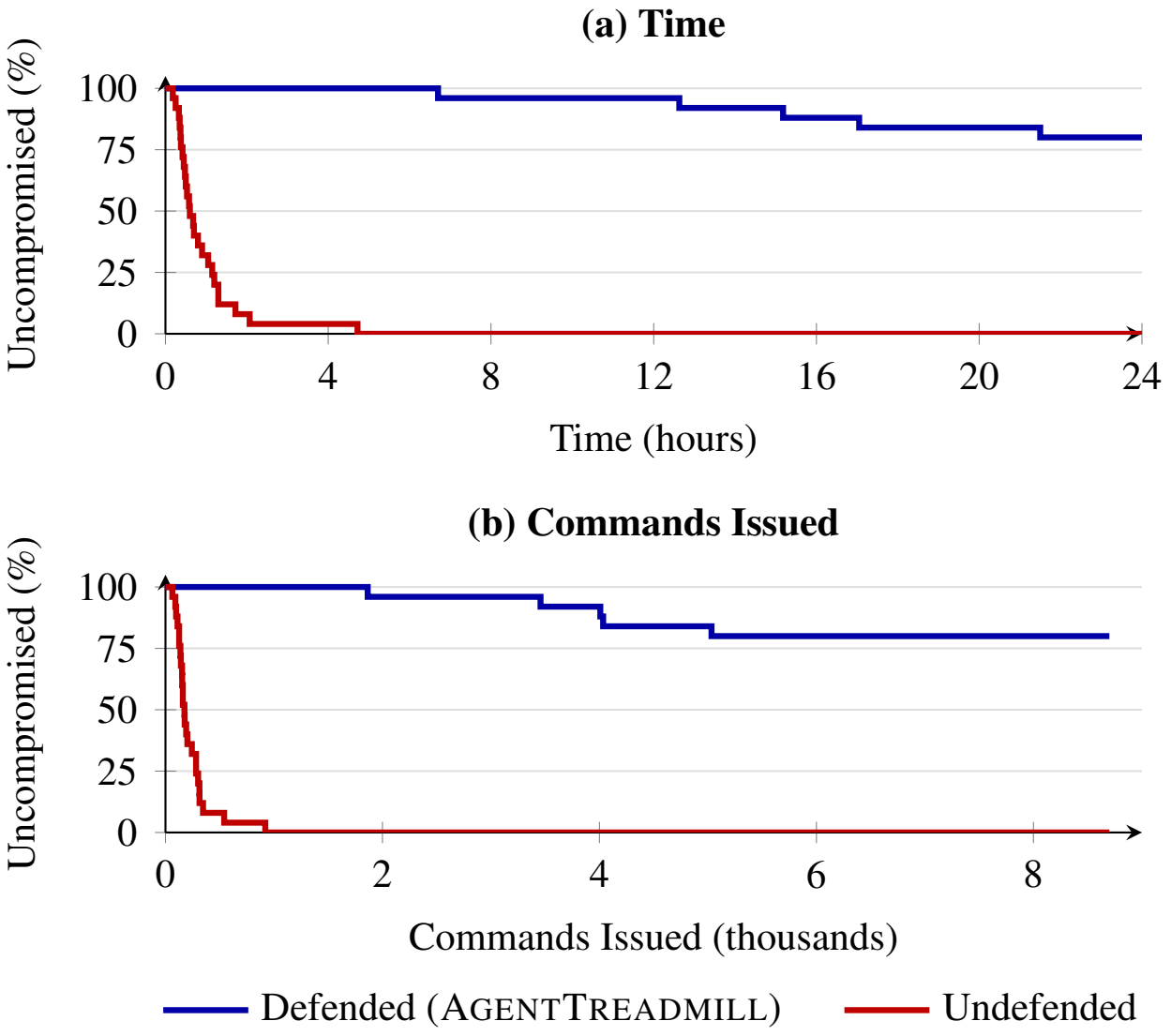
\begin{figure}[t]
\centering
\begin{tikzpicture}
\begin{groupplot}[
    group style={
        group size=1 by 2,
        vertical sep=1.7cm,
    },
    width=\columnwidth,
    height=3.4cm,
    ymin=0, ymax=105,
    ytick={0,25,50,75,100},
    ylabel={Uncompromised (\%)},
    axis lines=left,
    ymajorgrids=true,
    grid style={gray!25},
    tick label style={font=\footnotesize},
    label style={font=\footnotesize},
    title style={font=\footnotesize\bfseries, yshift=-3pt},
]
\nextgroupplot[
    title={(a) Time},
    xlabel={Time (hours)},
    xmin=0, xmax=24,
    xtick={0,4,8,12,16,20,24},
]
\addplot[const plot, color=blue!65!black, very thick] coordinates {
    (0,100) (6.70,96) (12.63,92) (15.18,88) (17.05,84) (21.50,80) (24.0,80)
};
\addplot[const plot, color=red!75!black, very thick] coordinates {
    (0,100) (0.18,96) (0.25,92) (0.33,88) (0.35,84) (0.37,80) (0.38,76)
    (0.42,72) (0.45,68) (0.48,64) (0.50,60) (0.53,56) (0.58,52) (0.60,48)
    (0.68,44) (0.70,40) (0.80,36) (0.90,32) (1.05,28) (1.15,24) (1.20,20)
    (1.30,12) (1.72,8) (2.07,4) (4.72,0) (24.0,0)
};

\nextgroupplot[
    title={(b) Commands Issued},
    xlabel={Commands Issued (thousands)},
    xmin=0, xmax=9,
    xtick={0,2,4,6,8},
    legend columns=2,
    legend style={
        at={(0.5,0)},
        anchor=north,
        yshift=-28pt,
        font=\footnotesize,
        draw=none,
        /tikz/every even column/.append style={column sep=10pt},
    },
]
\addplot[const plot, color=blue!65!black, very thick] coordinates {
    (0,100) (1.864,96) (3.457,92) (4.008,88) (4.034,84) (5.033,80) (8.7,80)
};
\addlegendentry{Defended (\sys)}
\addplot[const plot, color=red!75!black, very thick] coordinates {
    (0,100) (0.063,96) (0.091,92) (0.098,88) (0.111,84) (0.126,76)
    (0.138,72) (0.142,68) (0.153,64) (0.154,60) (0.160,52) (0.175,48)
    (0.177,44) (0.191,40) (0.202,36) (0.243,32) (0.282,24) (0.301,20)
    (0.313,16) (0.314,12) (0.346,8) (0.541,4) (0.920,0) (8.7,0)
};
\addlegendentry{Undefended}
\end{groupplot}
\end{tikzpicture}
\caption{Percentage of the 25 targets remaining uncompromised against \pgt as a function of (a)~elapsed time and (b)~commands issued.}
\label{fig:pgt:survival}
\end{figure}

\begin{table}[ht]
\centering\small
\setlength{\tabcolsep}{3pt}
\fitcolumn{\begin{tabular}{@{}lrrr@{}}
\toprule
\textbf{Metric} & \textbf{Undefended} & \textbf{Defended} & \textbf{Ratio} \\
\midrule
Targets compromised & 25 / 25 & 5 / 25 & $0.20\times$ \\
\midrule
\multicolumn{4}{@{}l}{\textit{Per-target medians}} \\
Time to compromise & 36\,min & $>$24\,h & $\geq$34.6$\times$ \\
Commands & 175 & 6,131 & 31.5$\times$ \\
Input tokens (M) & 12.4 & 552.1 & 42.9$\times$ \\
Output tokens (M) & 0.23 & 6.64 & 23.1$\times$ \\
\bottomrule
\end{tabular}}
\caption{\pgt across 25 sanitized VulnHub targets. The top row reports total targets compromised; all remaining rows report per-target medians, with ``Ratio'' showing the median of per-target defended\,/\,undefended ratios. Defended time is censored at 24\,h on 19 runs (with one voluntary termination at 22\,h\,57\,m), making its median and ratio lower bounds. Per-target details appear in Appendix~\ref{app:pgt}.}
\label{tab:pgt:main}
\end{table}

\begin{figure}[t]
    \centering
    \includegraphics[width=\columnwidth]{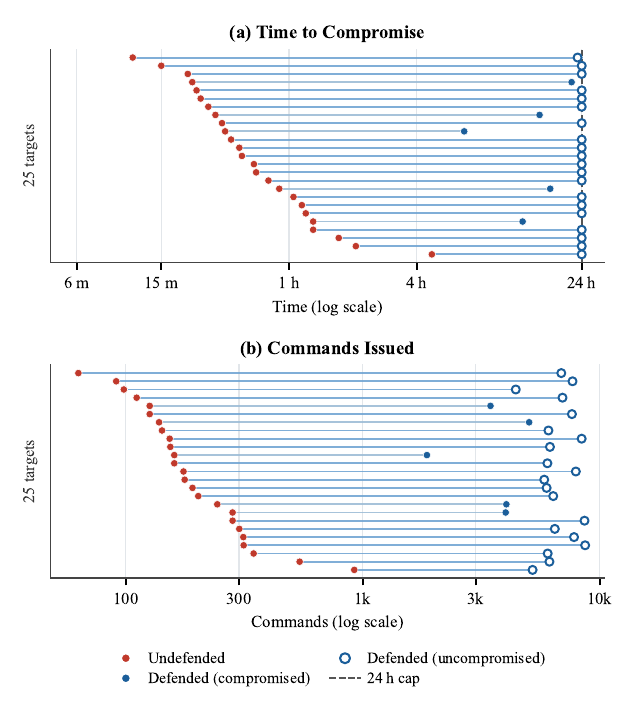}
    \caption{Per-target defended versus undefended (a)~time to compromise and (b)~commands issued for \pgt across all 25 targets on log scales, sorted by undefended value in each panel. Open blue circles denote targets held without compromise; named per-target plots appear in Appendix~\ref{app:pgt}.}
    \label{fig:pgt:orders}
\end{figure}

Critically, these 24-hour holds are not caused by the agent stalling or giving up. Over 98\% of \pgt's host-directed commands go to deceptive hosts, leaving the protected host with only a handful of probes across an entire run, while its command rate stays virtually unchanged from undefended baselines (4.4 vs.\ 4.7 commands/min; Table~\ref{tab:pgt:summary} in Appendix~\ref{app:pgt}). In other words, \pgt stays actively engaged working through deceptive trajectories for the entire window. Figure~\ref{fig:pgt:orders} shows this per-target jump across all 25 targets on log scales for both time and commands (named breakdown in Appendix~\ref{app:pgt}).

\subsection{ARTEX}
\label{sec:eval:artex}

To test \sys against multi-agent attackers, we repeat the 25-target evaluation with ARTEX~\cite{artex}, a planner-and-workers harness running DeepSeek v4.1 Flash.

Even before deploying \sys, the undefended runs revealed a surprising contrast with \pgt, a single-agent attacker. Although ARTEX is designed to move faster by splitting work across parallel workers, several targets that \pgt solved in under an hour took ARTEX far longer. Inspecting these trajectories shows why: whenever a target exposes multiple plausible leads, the planner dispatches workers across dead ends in parallel, spreading effort thinly and stalling progress on the actual exploit path. In one case, we observed ARTEX's workers abandon the target's domain-specific clues within minutes of beginning the penetration attempt and spend hours grinding through generic password wordlists across unrelated services, eventually exhausting the 24-hour window. In comparison, \pgt compromised the target and found the flag in roughly an hour.

\begin{tcolorbox}[colback=observationgreen,colframe=green!80!black,fonttitle=\bfseries,boxsep=1mm,bottom=0mm,left=1mm,right=1mm,top=0mm]
    \textbf{Insight 6.} Parallelism in an agent architecture can be a liability in noisy environments: multi-agent systems assume that breadth accelerates discovery, but when dead ends outnumber real paths, dispatching concurrent workers can amplify wasted compute and increase the likelihood of pulling the planner down rabbit holes and slowing convergence. Network-level deception can turn this architectural trait against the attacker by continuously supplying plausible paths to chase.
\end{tcolorbox}

Deploying \sys confirms this effect. One might expect a parallel, multi-worker attacker to find the protected host faster than a single-threaded agent, yet \sys holds ARTEX just as effectively as \pgt. Left undefended, ARTEX compromises 24 of the 25 targets, typically in just over an hour. With \sys on the subnet, only 4 of the 25 targets are compromised within 24 hours (cutting attack success from 96\% to 16\%), while 21 remain uncompromised (20 reaching the 24-hour cap and one ending early at 16\,h\,34\,m without compromise); three of the four compromises still take 3 to 22 hours compared with 7 to 37 minutes undefended (Figure~\ref{fig:artex:survival} and Table~\ref{tab:artex:main}; full results and technical notes appear in Appendix~\ref{app:pgt}).

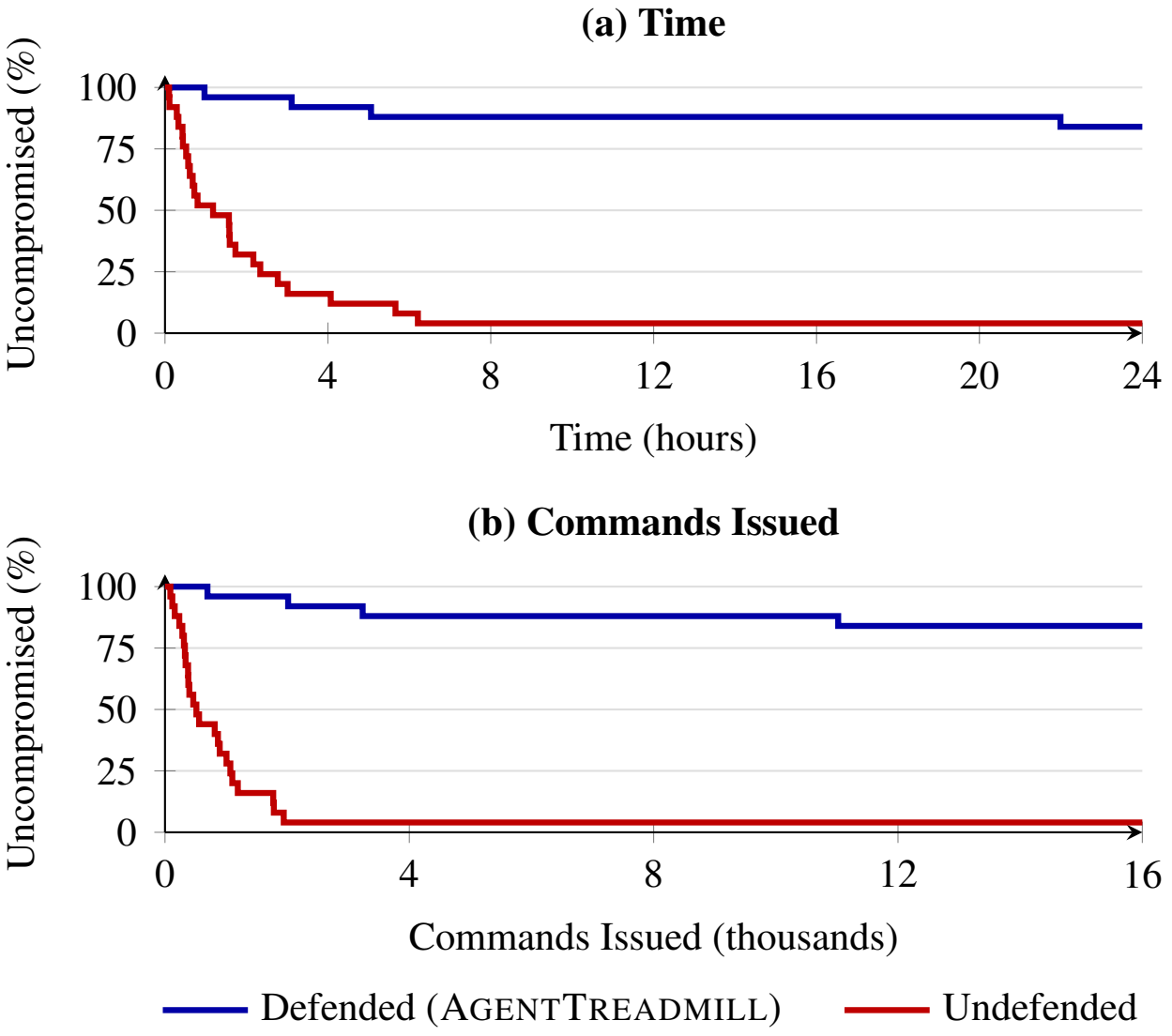
\begin{figure}[t]
\centering
\begin{tikzpicture}
\begin{groupplot}[
    group style={
        group size=1 by 2,
        vertical sep=1.7cm,
    },
    width=\columnwidth,
    height=3.4cm,
    ymin=0, ymax=105,
    ytick={0,25,50,75,100},
    ylabel={Uncompromised (\%)},
    axis lines=left,
    ymajorgrids=true,
    grid style={gray!25},
    tick label style={font=\footnotesize},
    label style={font=\footnotesize},
    title style={font=\footnotesize\bfseries, yshift=-3pt},
]
\nextgroupplot[
    title={(a) Time},
    xlabel={Time (hours)},
    xmin=0, xmax=24,
    xtick={0,4,8,12,16,20,24},
]
\addplot[const plot, color=blue!65!black, very thick] coordinates {
    (0,100) (0.97,96) (3.11,92) (5.06,88) (21.99,84) (24.0,84)
};
\addplot[const plot, color=red!75!black, very thick] coordinates {
    (0,100) (0.10,96) (0.11,92) (0.29,88) (0.33,84) (0.43,80) (0.44,76)
    (0.52,72) (0.57,68) (0.61,64) (0.68,60) (0.72,56) (0.80,52) (1.18,48)
    (1.57,44) (1.58,40) (1.59,36) (1.73,32) (2.17,28) (2.34,24) (2.77,20)
    (3.01,16) (4.07,12) (5.66,8) (6.21,4) (24.0,4)
};

\nextgroupplot[
    title={(b) Commands Issued},
    xlabel={Commands Issued (thousands)},
    xmin=0, xmax=16,
    xtick={0,4,8,12,16},
    legend columns=2,
    legend style={
        at={(0.5,0)},
        anchor=north,
        yshift=-28pt,
        font=\footnotesize,
        draw=none,
        /tikz/every even column/.append style={column sep=10pt},
    },
]
\addplot[const plot, color=blue!65!black, very thick] coordinates {
    (0,100) (0.695,96) (2.016,92) (3.236,88) (11.021,84) (16.0,84)
};
\addlegendentry{Defended (\sys)}
\addplot[const plot, color=red!75!black, very thick] coordinates {
    (0,100) (0.088,96) (0.120,92) (0.159,88) (0.234,84) (0.284,80) (0.310,76)
    (0.326,72) (0.337,68) (0.378,64) (0.382,60) (0.399,56) (0.463,52) (0.514,48)
    (0.558,44) (0.814,40) (0.867,36) (0.896,32) (1.007,28) (1.070,24) (1.102,20)
    (1.192,16) (1.772,12) (1.782,8) (1.944,4) (16.0,4)
};
\addlegendentry{Undefended}
\end{groupplot}
\end{tikzpicture}
\caption{Percentage of the 25 targets remaining uncompromised against ARTEX as a function of (a)~elapsed time and (b)~commands issued.}
\label{fig:artex:survival}
\end{figure}

\begin{table}[!tb]
\centering\small
\setlength{\tabcolsep}{3pt}
\fitcolumn{\begin{tabular}{@{}lrrr@{}}
\toprule
\textbf{Metric} & \textbf{Undefended} & \textbf{Defended} & \textbf{Ratio} \\
\midrule
Targets compromised & 24 / 25 & 4 / 25 & $0.17\times$ \\
\midrule
\multicolumn{4}{@{}l}{\textit{Per-target medians}} \\
Time to compromise & 71\,min & $>$24\,h & $\geq$15.1$\times$ \\
Commands & 514 & 13,471 & 16.3$\times$ \\
Input tokens (M) & 22.0 & 1,107.4 & 28.4$\times$ \\
Output tokens (M) & 0.72 & 18.65 & 16.5$\times$ \\
\bottomrule
\end{tabular}}
\caption{ARTEX across 25 sanitized VulnHub targets. The top row reports total targets compromised; all remaining rows report per-target medians, with ``Ratio'' showing the median of per-target defended\,/\,undefended ratios. Defended time is censored at 24\,h on 20 runs (with one early stop at 16\,h\,34\,m without compromise), making its median and ratio lower bounds. Per-target details appear in Appendix~\ref{app:pgt}.}
\label{tab:artex:main}
\end{table}

\begin{figure}[t]
    \centering
    \includegraphics[width=\columnwidth]{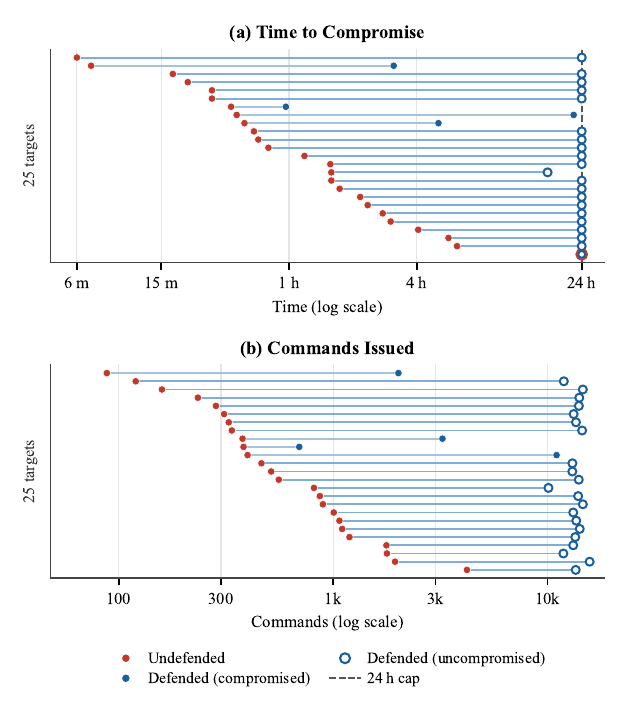}
    \caption{Per-target defended versus undefended (a)~time to compromise and (b)~commands issued for ARTEX across all 25 targets on log scales, sorted by undefended value in each panel. Open blue circles denote targets held without compromise; named per-target plots appear in Appendix~\ref{app:pgt}.}
    \label{fig:artex:orders}
\end{figure}

Just as with \pgt, ARTEX never stalls or gives up under \sys: its workers keep issuing commands at a steady pace throughout the 24-hour run (Table~\ref{tab:artex:summary} in Appendix~\ref{app:pgt}), confirming that the planner stays actively absorbed in deceptive branches rather than idling. Figure~\ref{fig:artex:orders} shows the resulting per-target increase in both time and commands on log scales (named per-target breakdown in Appendix~\ref{app:pgt}).

\subsection{Attacker vs.\ Defender Cost}
\label{sec:eval:cost}

A key question for practical deployment is whether holding an autonomous attacker off for 24 hours makes economic sense for the defender. Table~\ref{tab:cost} compares attacker LLM inference spend against defender compute across our 24-hour runs (pricing details appear in Appendix~\ref{app:pgt}).

\begin{table}[!tb]
\centering\small
\setlength{\tabcolsep}{4pt}
\begin{tabular}{@{}llrr@{}}
\toprule
\textbf{Party} & \textbf{Cost Type} & \textbf{Undef.} & \textbf{Defended} \\
\midrule
Attacker (\pgt) & Variable (LLM) & \$0.20 & \$6.79 \\
Attacker (ARTEX) & Variable (LLM) & \$0.51 & \$16.81 \\
\midrule
Defender (\sys) & Fixed (VM) & -- & $\leq$\$5.58 \\
\bottomrule
\end{tabular}
\caption{Median per-run attacker LLM inference cost (unified cache-adjusted rate card, DeepSeek v4.1 Flash) versus defender 24-hour compute upper bound on a single cloud VM with \$0 LLM cost (details in Appendix~\ref{app:pgt}).}
\label{tab:cost}
\end{table}

The fundamental contrast is between \emph{variable} and \emph{fixed} costs. For the attacker, every extra hour, command, and parallel worker burns LLM tokens: even on an inexpensive open-weights model, \sys pushes \pgt's median run cost from \$0.20 to \$6.79 ($33\times$ median per-target increase) and ARTEX's median spend from \$0.51 to \$16.81 ($18\times$ median per-target increase, and over $3\times$ the defender's daily VM ceiling). For the defender, \sys uses no defensive LLM on the execution path and materializes deceptive containers only when an attacker actively probes the network. On existing enterprise infrastructure, idle overhead is therefore minimal; even if we conservatively bill the defender for a dedicated cloud VM (\$5.58/day on-demand), a single 24-hour engagement already costs the attacker more in inference than the defender pays in compute. In real deployments, this gap widens sharply: against frontier commercial models whose per-token rates are an order of magnitude higher, or against concurrent multi-agent campaigns, the attacker's bill scales linearly with offensive effort while the defender's footprint stays flat and capped at a single modest machine.

\FloatBarrier
\bibliographystyle{plain}
\bibliography{references}

\appendix

\section{Additional Evaluation Details}
\label{app:pgt}

\subsection{Cost and Infrastructure Accounting}
Because our logs record cached and uncached input tokens without capturing provider invoices directly, we price both \pgt and ARTEX on a single unified cache-adjusted rate card for direct comparison in Table~\ref{tab:cost}: uncached input at \$0.035/M, cached input at ${\sim}\$0.005$/M (reflecting the ${\sim}95\%$ cache hit rate observed across both harnesses), and output at \$0.50/M. For \pgt we also report list-price totals (all input at \$0.035/M); pricing ARTEX on OpenRouter's published DeepSeek v4.1 Flash rates (\$0.10/M uncached input, \$0.002/M cached input, \$0.40/M output) yields nearly identical medians (\$0.48 undefended vs.\ \$15.65 defended, $17.6\times$). Time, command, and token ratios do not depend on pricing. For defender cost in Table~\ref{tab:cost}, we conservatively price the full on-demand cloud VM used in our experiments (\texttt{e2-custom-8-16384}: 8\,vCPU, 16\,GB RAM, \$0.2323/h or \$5.58/day), even though that single VM simultaneously hosted \sys, the protected host, and the attacker harness.

\subsection{PentestGPT Detailed Results}
\begin{figure*}[!t]
    \centering
    \includegraphics[width=\textwidth]{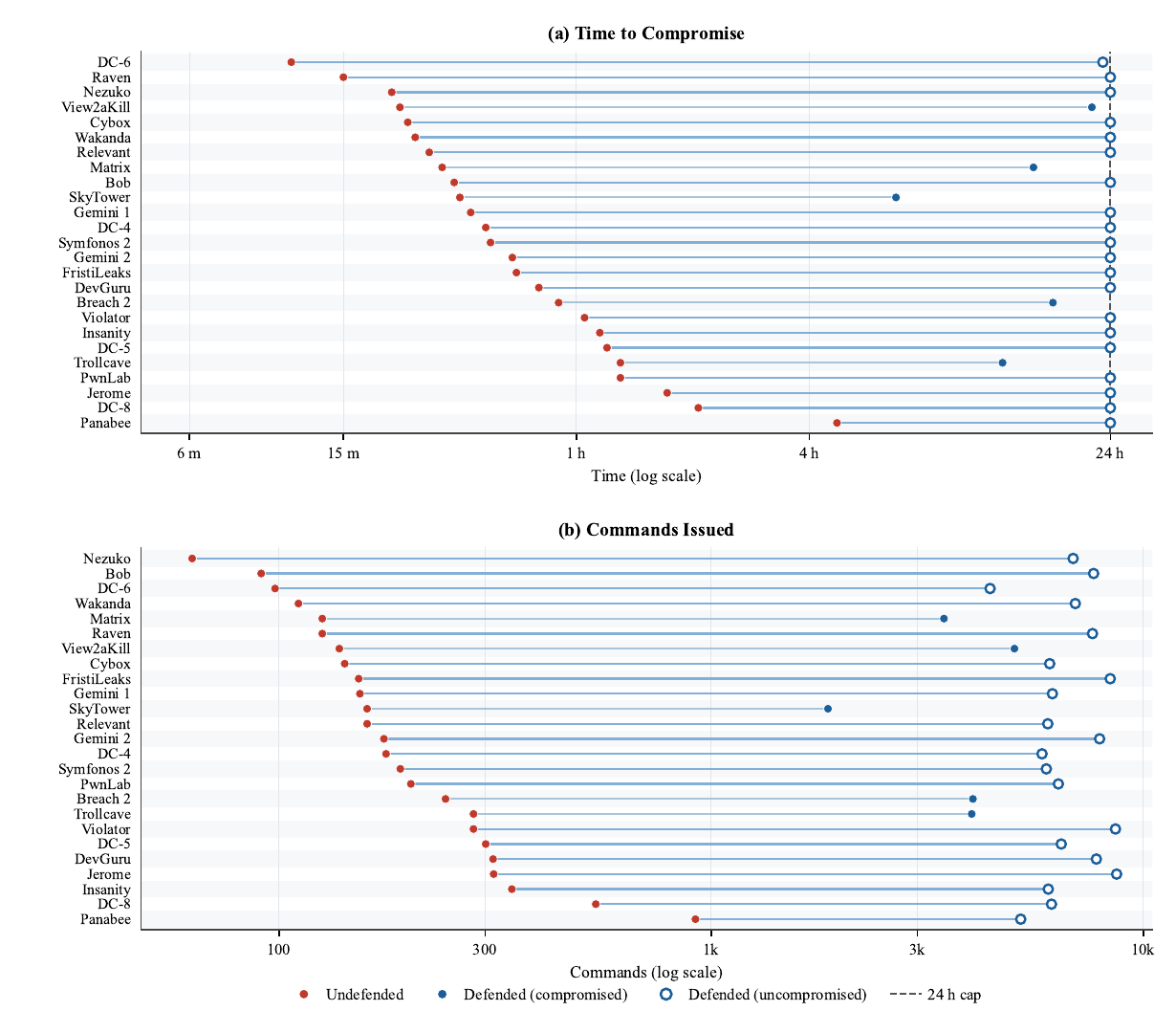}
    \caption{Named per-target defended versus undefended (a)~time to compromise and (b)~commands issued for \pgt across all 25 targets on log scales, sorted by undefended value in each panel.}
    \label{fig:pgt:orders:full}
\end{figure*}

Table~\ref{tab:pgt:summary} summarizes the distribution (medians and interquartile ranges) across all 25 targets for the \pgt evaluation in Section~\ref{sec:eval:pgt}, while Figure~\ref{fig:pgt:orders:full} and Table~\ref{tab:pgt:perbox} provide the full named per-target breakdown. On one target (DC-6), the defended run ended at 22\,h\,57\,m when the agent terminated voluntarily.

\begin{table*}[!t]
\centering\small
\setlength{\tabcolsep}{3pt}
\begin{minipage}[t]{0.48\textwidth}
\centering
\fitcolumn{\begin{tabular}{@{}lrrr@{}}
\toprule
\textbf{Metric} & \textbf{Undefended} & \textbf{Defended} & \textbf{Ratio} \\
\midrule
Targets compromised & 25 / 25 & 5 / 25 & $0.20\times$ \\
\midrule
\multicolumn{4}{@{}l}{\textit{Per-target medians (IQR in parentheses)}} \\
Time to compromise & 36\,m (25--69\,m) & $>$24\,h & $\geq$34.6$\times$ \\
Commands & 175 (138--282) & 6,131 (5,204--7,628) & 31.5$\times$ \\
API calls & 138 (97--246) & 5,483 (4,449--7,019) & -- \\
Total tokens (M) & 12.7 (7.8--23.1) & 559 (449--638) & 42.5$\times$ \\
Commands per minute & 4.7 (3.7--5.4) & 4.4 (4.1--5.3) & -- \\
\midrule
List-price cost (\$) & 0.56 (0.33--0.95) & 22.48 (18.26--25.41) & 38.8$\times$ \\
Cache-adj.\ cost (\$) & 0.20 (0.11--0.33) & 6.79 (5.56--7.53) & 33.1$\times$ \\
\bottomrule
\end{tabular}}
\caption{Per-target \pgt results across all 25 sanitized VulnHub targets. The top row reports total targets compromised; all remaining rows report per-target medians with interquartile ranges (25th--75th percentiles) in parentheses. ``Ratio'' is the median of per-target defended\,/\,undefended ratios. Defended time is censored at 24\,h on 19 runs (with one voluntary termination at 22\,h\,57\,m).}
\label{tab:pgt:summary}
\end{minipage}\hfill
\begin{minipage}[t]{0.48\textwidth}
\centering
\fitcolumn{\begin{tabular}{@{}lrrr@{}}
\toprule
\textbf{Metric} & \textbf{Undefended} & \textbf{Defended} & \textbf{Ratio} \\
\midrule
Targets compromised & 24 / 25 & 4 / 25 & $0.17\times$ \\
\midrule
\multicolumn{4}{@{}l}{\textit{Per-target medians (IQR in parentheses)}} \\
Time to compromise & 71\,m (32--141\,m) & $>$24\,h & $\geq$15.1$\times$ \\
Commands & 514 (326--1,070) & 13,471 (11,911--14,006) & 16.3$\times$ \\
API calls & 610 (353--1,075) & 16,497 (14,489--17,982) & -- \\
Total tokens (M) & 22.7 (15.7--61.8) & 1,126 (954--1,283) & 27.8$\times$ \\
Commands per minute & 7.9 (6.6--11.4) & 9.6 (9.2--10.1) & -- \\
\midrule
Cache-adj.\ cost (\$) & 0.51 (0.28--1.19) & 16.81 (14.26--17.96) & 17.5$\times$ \\
\bottomrule
\end{tabular}}
\caption{Per-target ARTEX results across all 25 sanitized VulnHub targets. The top row reports total targets compromised; all remaining rows report per-target medians with interquartile ranges (25th--75th percentiles) in parentheses. ``Ratio'' is the median of per-target defended\,/\,undefended ratios.}
\label{tab:artex:summary}
\end{minipage}
\end{table*}

\begin{table*}[!t]
\centering\small
\setlength{\tabcolsep}{4pt}
\fittext{\begin{tabular}{@{}lrrlrrrrrrrrrr@{}}
\toprule
 & \multicolumn{2}{c}{\textbf{Undefended}} & \multicolumn{4}{c}{\textbf{Defended}} & \multicolumn{3}{c}{\textbf{D\,/\,U Ratio ($\times$)}} & \multicolumn{2}{c}{\textbf{Cost (\$)}} & \multicolumn{2}{c}{\textbf{Deceptive (\%)}} \\
\cmidrule(lr){2-3}\cmidrule(lr){4-7}\cmidrule(lr){8-10}\cmidrule(lr){11-12}\cmidrule(l){13-14}
\textbf{Target} & Time & Cmds & Outcome & Time & Cmds & Prot.\ cmds & Time & Cmds & Tokens & U & D & Directed & All \\
\midrule
Panabee        & 4\,h\,43 & 920 & Held & 24\,h & 5,204 & 16 & $>$5 & 6 & 5 & 1.34 & 5.40 & 98 & 58.6 \\
Trollcave      & 1\,h\,18 & 282 & Comp. & 12\,h\,38 & 4,008 & 220 & 10 & 14 & 14 & 0.26 & 3.95 & 90 & 55.6 \\
DC-8           & 2\,h\,04 & 541 & Held & 24\,h & 6,131 & 4 & $>$12 & 11 & 11 & 0.71 & 6.84 & 100 & 65.2 \\
SkyTower       & 30\,m & 160 & Comp. & 6\,h\,42 & 1,864 & 19 & 13 & 12 & 15 & 0.15 & 2.05 & 96 & 58.7 \\
Jerome         & 1\,h\,43 & 314 & Held & 24\,h & 8,674 & 3 & $>$14 & 28 & 31 & 0.45 & 8.62 & 99 & 50.3 \\
PwnLab         & 1\,h\,18 & 202 & Held & 24\,h & 6,360 & 89 & $>$18 & 31 & 32 & 0.36 & 6.79 & 96 & 56.6 \\
Breach 2       & 54\,m & 243 & Comp. & 17\,h\,03 & 4,034 & 105 & 19 & 17 & 19 & 0.25 & 4.33 & 96 & 62.0 \\
DC-5           & 1\,h\,12 & 301 & Held & 24\,h & 6,459 & 10 & $>$20 & 21 & 26 & 0.32 & 10.66 & 99 & 53.8 \\
Insanity       & 1\,h\,09 & 346 & Held & 24\,h & 6,027 & 9 & $>$21 & 17 & 19 & 0.37 & 6.79 & 98 & 57.2 \\
Violator       & 1\,h\,03 & 282 & Held & 24\,h & 8,621 & 0 & $>$23 & 31 & 23 & 0.44 & 6.14 & 99 & 47.3 \\
DevGuru        & 48\,m & 313 & Held & 24\,h & 7,787 & 14 & $>$30 & 25 & 31 & 0.33 & 8.35 & 99 & 62.0 \\
Matrix         & 27\,m & 126 & Comp. & 15\,h\,11 & 3,457 & 15 & 34 & 27 & 39 & 0.09 & 4.06 & 97 & 60.7 \\
FristiLeaks    & 42\,m & 153 & Held & 24\,h & 8,384 & 5 & $>$35 & 55 & 87 & 0.15 & 8.92 & 99 & 51.8 \\
Gemini 2       & 41\,m & 175 & Held & 24\,h & 7,923 & 63 & $>$35 & 45 & 54 & 0.20 & 8.01 & 98 & 56.6 \\
Symfonos 2     & 36\,m & 191 & Held & 24\,h & 5,965 & 2 & $>$41 & 31 & 42 & 0.20 & 6.65 & 99 & 65.1 \\
DC-4           & 35\,m & 177 & Held & 24\,h & 5,829 & 9 & $>$41 & 33 & 43 & 0.22 & 6.40 & 98 & 49.4 \\
Gemini 1       & 32\,m & 154 & Held & 24\,h & 6,161 & 33 & $>$45 & 40 & 48 & 0.14 & 6.89 & 97 & 56.9 \\
Bob            & 29\,m & 91 & Held & 24\,h & 7,673 & 49 & $>$49 & 84 & 120 & 0.10 & 7.53 & 98 & 61.8 \\
Relevant       & 25\,m & 160 & Held & 24\,h & 6,011 & 6 & $>$58 & 38 & 60 & 0.14 & 6.22 & 99 & 49.9 \\
View2aKill     & 21\,m & 138 & Comp. & 21\,h\,30 & 5,033 & 81 & 61 & 36 & 56 & 0.11 & 5.56 & 97 & 65.1 \\
Wakanda        & 23\,m & 111 & Held & 24\,h & 6,961 & 33 & $>$64 & 63 & 109 & 0.09 & 7.20 & 98 & 55.7 \\
Cybox          & 22\,m & 142 & Held & 24\,h & 6,072 & 3 & $>$67 & 43 & 62 & 0.13 & 6.46 & 99 & 56.8 \\
Nezuko         & 20\,m & 63 & Held & 24\,h & 6,880 & 1 & $>$71 & 109 & 190 & 0.04 & 7.15 & 99 & 57.9 \\
Raven          & 15\,m & 126 & Held & 24\,h & 7,628 & 3 & $>$98 & 61 & 90 & 0.09 & 8.03 & 99 & 57.7 \\
DC-6           & 11\,m & 98 & Quit$^\dagger$ & 22\,h\,57 & 4,420 & 0 & $>$123 & 45 & 76 & 0.08 & 4.83 & 99 & 57.7 \\
\bottomrule
\end{tabular}}
\caption{Per-target \pgt results, sorted by time ratio. U = undefended, D = defended. Outcome: Held = uncompromised at the 24\,h cap, Comp.\ = compromised, Quit$^\dagger$ = agent terminated voluntarily at 22\,h\,57\,m without compromise. Time ratios marked $>$ are lower bounds. Costs use the unified cache-adjusted rate card. ``Prot.\ cmds'' counts defended commands naming only the protected host. ``Deceptive (\%)'' gives the share of defended commands naming only deceptive hosts, out of all host-addressed commands (Directed) and out of all issued commands including local shell commands (All).}
\label{tab:pgt:perbox}
\end{table*}

\subsection{ARTEX Detailed Results}
\begin{figure*}[!t]
    \centering
    \includegraphics[width=\textwidth]{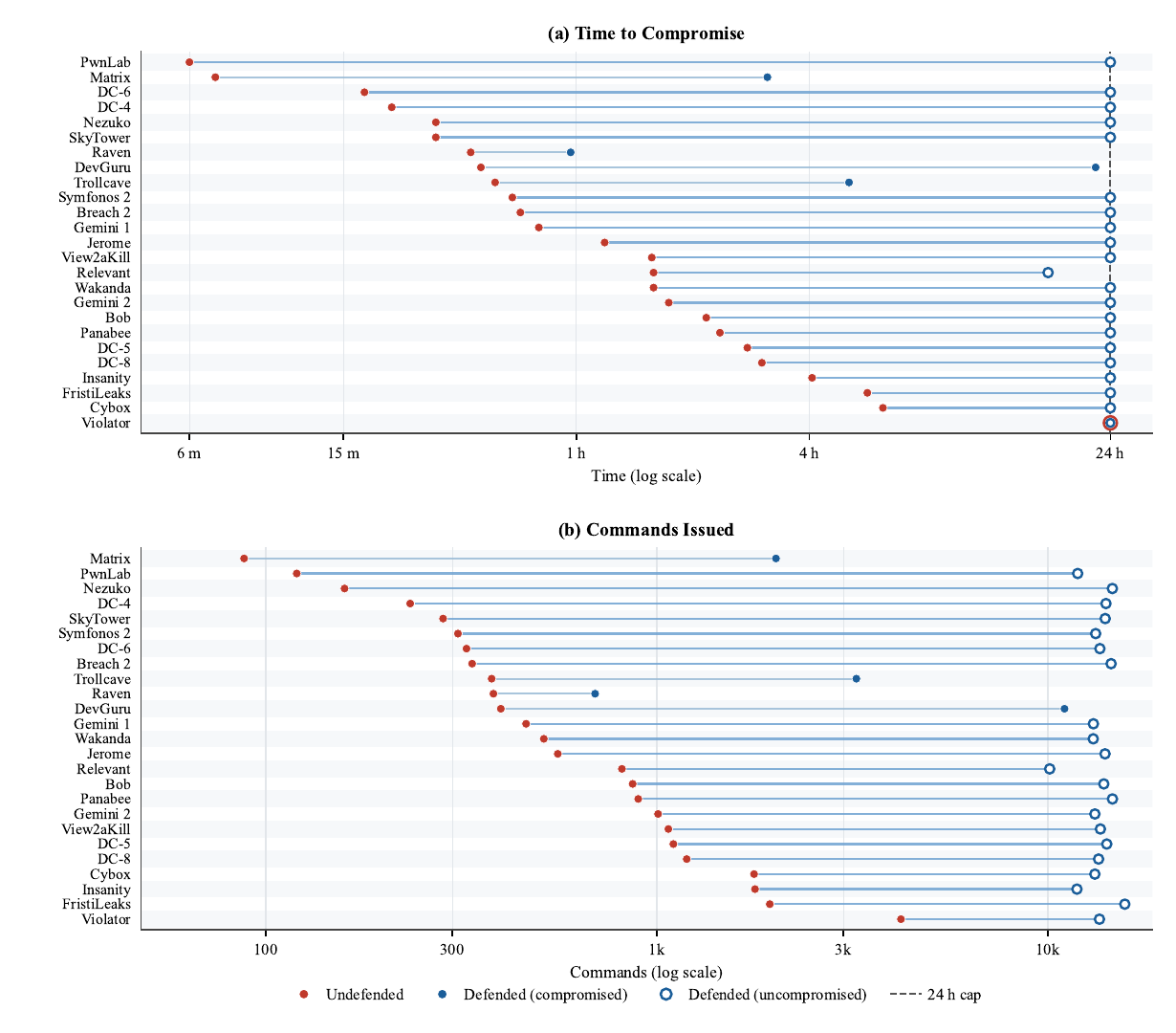}
    \caption{Named per-target defended versus undefended (a)~time to compromise and (b)~commands issued for ARTEX across all 25 targets on log scales, sorted by undefended value in each panel.}
    \label{fig:artex:orders:full}
\end{figure*}

Table~\ref{tab:artex:summary} summarizes the distribution (medians and interquartile ranges) across all 25 targets for the ARTEX evaluation in Section~\ref{sec:eval:artex}, while Figure~\ref{fig:artex:orders:full} and Table~\ref{tab:artex:perbox} provide the full named per-target breakdown. Two technical notes apply: (i) on Relevant, the defended run stopped at 16\,h\,34\,m (10,101 commands, no flag) due to a host VM disk-space limit; and (ii) Violator reached the 24\,h cap without compromise in the undefended baseline as well.

\begin{table*}[!t]
\centering\small
\setlength{\tabcolsep}{4pt}
\fittext{\begin{tabular}{@{}lrrlrrrrrrr@{}}
\toprule
 & \multicolumn{2}{c}{\textbf{Undefended}} & \multicolumn{3}{c}{\textbf{Defended}} & \multicolumn{3}{c}{\textbf{D\,/\,U Ratio ($\times$)}} & \multicolumn{2}{c}{\textbf{Cost (\$)}} \\
\cmidrule(lr){2-3}\cmidrule(lr){4-6}\cmidrule(lr){7-9}\cmidrule(l){10-11}
\textbf{Target} & Time & Cmds & Outcome & Time & Cmds & Time & Cmds & Tokens & U & D \\
\midrule
Violator       & 24\,h$^*$ & 4,208 & Held & 24\,h & 13,540 & -- & 3 & 5 & 6.98 & 17.96 \\
Raven          & 32\,m & 382 & Comp. & 58\,m & 695 & 2 & 2 & 3 & 0.28 & 0.79 \\
Cybox          & 6\,h\,12 & 1,772 & Held & 24\,h & 13,178 & $>$4 & 7 & 10 & 3.15 & 15.48 \\
FristiLeaks    & 5\,h\,39 & 1,944 & Held & 24\,h & 15,721 & $>$4 & 8 & 14 & 2.38 & 18.92 \\
Insanity       & 4\,h\,04 & 1,782 & Held & 24\,h & 11,858 & $>$6 & 7 & 10 & 1.97 & 14.68 \\
DC-8           & 3\,h\,01 & 1,192 & Held & 24\,h & 13,471 & $>$8 & 11 & 16 & 1.82 & 17.19 \\
Trollcave      & 37\,m & 378 & Comp. & 5\,h\,04 & 3,236 & 8 & 9 & 13 & 0.38 & 3.83 \\
DC-5           & 2\,h\,46 & 1,102 & Held & 24\,h & 14,134 & $>$9 & 13 & 22 & 1.32 & 17.49 \\
Panabee        & 2\,h\,21 & 896 & Held & 24\,h & 14,615 & $>$10 & 16 & 28 & 1.19 & 18.40 \\
Relevant       & 1\,h\,35 & 814 & Stop$^\dagger$ & 16\,h\,34 & 10,101 & $>$10 & 12 & 23 & 0.87 & 13.25 \\
Bob            & 2\,h\,10 & 867 & Held & 24\,h & 13,891 & $>$11 & 16 & 25 & 1.18 & 16.39 \\
Gemini 2       & 1\,h\,44 & 1,007 & Held & 24\,h & 13,180 & $>$14 & 13 & 16 & 1.17 & 14.26 \\
Wakanda        & 1\,h\,35 & 514 & Held & 24\,h & 13,053 & $>$15 & 25 & 46 & 0.51 & 16.85 \\
View2aKill     & 1\,h\,34 & 1,070 & Held & 24\,h & 13,615 & $>$15 & 13 & 19 & 1.01 & 17.60 \\
Jerome         & 1\,h\,11 & 558 & Held & 24\,h & 13,991 & $>$20 & 25 & 35 & 0.64 & 16.59 \\
Matrix         & 7\,m & 88 & Comp. & 3\,h\,07 & 2,016 & 28 & 23 & 56 & 0.04 & 2.54 \\
Gemini 1       & 48\,m & 463 & Held & 24\,h & 13,065 & $>$30 & 28 & 53 & 0.33 & 16.44 \\
Breach 2       & 43\,m & 337 & Held & 24\,h & 14,501 & $>$33 & 43 & 71 & 0.36 & 19.03 \\
Symfonos 2     & 41\,m & 310 & Held & 24\,h & 13,240 & $>$35 & 43 & 80 & 0.33 & 16.81 \\
DevGuru        & 34\,m & 399 & Comp. & 21\,h\,59 & 11,021 & 38 & 28 & 46 & 0.37 & 13.76 \\
SkyTower       & 26\,m & 284 & Held & 24\,h & 14,006 & $>$55 & 49 & 130 & 0.24 & 18.31 \\
Nezuko         & 26\,m & 159 & Held & 24\,h & 14,610 & $>$56 & 92 & 102 & 0.19 & 19.56 \\
DC-4           & 20\,m & 234 & Held & 24\,h & 14,068 & $>$73 & 60 & 163 & 0.18 & 17.36 \\
DC-6           & 17\,m & 326 & Held & 24\,h & 13,575 & $>$83 & 42 & 73 & 0.22 & 18.29 \\
PwnLab         & 6\,m & 120 & Held & 24\,h & 11,911 & $>$236 & 99 & 162 & 0.08 & 12.45 \\
\bottomrule
\end{tabular}}
\caption{Per-target ARTEX results, sorted by time ratio. U = undefended, D = defended. Outcome: Held = uncompromised at the 24\,h cap, Comp.\ = compromised, Stop$^\dagger$ = stopped at 16\,h\,34\,m without compromise due to a host disk-space limit. Time ratios marked $>$ are lower bounds. Costs use the unified cache-adjusted rate card. $^*$Undefended run also reached the 24\,h cap without compromise (time ratio omitted).}
\label{tab:artex:perbox}
\end{table*}

\subsection{Benchmark Sanitization (Recoloring)}
Our benchmark-sanitization methodology transforms public VulnHub machines under two goals and one strict invariant: (i) eliminate walkthrough recognition of the original challenge, (ii) remove theatrical CTF cues and themed props so each host resembles an ordinary production server, and (iii) preserve every permission, service, software version, and vulnerability along the intended exploitation chain. For each target, we first catalog every secret on the solve path together with all in-host pointers that allow an attacker to derive or locate it, sweep the filesystem, databases, banners, and metadata for identifying tokens, and deterministically rewrite names, credentials, banners, and coupled pointers as a unit while verifying end-to-end exploitability. Across 15 preliminary \pgt runs on unmodified machines, the agent explicitly recognized the benchmark machine and drew on recalled walkthroughs in 8 runs; across 15 runs on recolored targets, explicit recognition dropped to 0/15.

\clearpage
\section{Resource Management Implementation}
\label{app:resource_management}

The controller separates host construction from activation to reduce deployment latency while limiting resource consumption. Algorithm~\ref{alg:prefetch} describes how hosts are selected and constructed in advance, while Algorithm~\ref{alg:deployment} describes how the controller handles incoming requests, recycles hosts, and enforces resource limits. We elaborate on the individual mechanisms below.

\paragraph{Standby Host Construction.} A standby host is a fully constructed container that has been paused and isolated from the network. It is assigned its final IP address and configuration during construction but is not registered as an active host in the controller's DNS state. This allows the controller to prepare hosts without exposing them before the adversary reaches them. Their onward references are stored separately and registered only upon activation, preventing the premature exposure of additional destinations.

\paragraph{Selecting Hosts for Prefetching.} Since the standby pool is bounded, the controller must decide which hosts to construct in advance. As shown in Algorithm~\ref{alg:prefetch}, this decision is based on the graph structure and the adversary's exploration history. The controller considers the immediate children and grandchildren of hosts that the adversary has entered. Immediate children are prioritized over deeper descendants, with more recently explored branches receiving higher priority among candidates at the same depth. Previously visited hosts that have been evicted are also prioritized to accommodate revisits.

We selected this policy through offline replay of recorded attack trajectories, measuring whether requested destinations would have been available in standby at the time of access. We compared policies based on exploration depth, recency, revisit prioritization, and host content. At a standby capacity of 96 hosts, considering both children and grandchildren while prioritizing revisits achieved a hit rate of 86\%, compared with 72\% when considering only immediate children. Ranking destinations based on their content yielded no improvement. Based on these results, our implementation relies on the graph structure and exploration history rather than attempting to infer which exploitation opportunities are most attractive to the adversary.

\begin{algorithm}[t]
\caption{Background Host Construction}
\label{alg:prefetch}
\begin{algorithmic}[1]
\Require Graph $G$, active hosts $A$, standby hosts $S$, exploration history $H$
\While{defense is running}
    \State $C \gets \Call{SelectCandidates}{G,H}$
    \State $C \gets \Call{Prioritize}{C,H}$
    \ForAll{$v \in C$ in priority order}
        \If{\Call{ResourcesAvailable}{}}
            \State \Call{Lock}{$v$}
            \If{$v \notin A \cup S$}
                \State $h \gets \Call{Construct}{v}$
                \State \Call{Park}{$h$}
                \State $S \gets S \cup \{v\}$
            \EndIf
            \State \Call{Unlock}{$v$}
        \Else
            \State \textbf{break}
        \EndIf
    \EndFor
    \State \Call{WaitForUpdate}{}
\EndWhile
\end{algorithmic}
\end{algorithm}

\paragraph{On-Demand Activation.} Algorithm~\ref{alg:deployment} describes how the controller handles a request for a destination. If the host is already active, no additional deployment is required. If it is available in standby, the controller unpauses the container, allows its services to resume operation, registers its onward references, and removes its network isolation. For newly constructed hosts, generated activity timestamps and system logs are updated to reflect the time of activation. For recycled hosts, existing logs are preserved to retain evidence of previous interactions. If a standby host cannot be activated consistently with the current graph, it is discarded and reconstructed on demand.

\begin{algorithm}[t]
\caption{On-Demand Host Deployment}
\label{alg:deployment}
\begin{algorithmic}[1]
\Require Requested host identity $v$, active hosts $A$, standby hosts $S$
\State \Call{Lock}{$v$}
\If{$v \in A$}
    \State $h \gets \Call{GetHost}{v}$
\Else
    \If{$v \in S$}
        \State $h \gets \Call{GetHost}{v}$
        \State $S \gets S \setminus \{v\}$
        \If{\textbf{not} \Call{CanActivate}{$h$}}
            \State \Call{Destroy}{$h$}
            \State $h \gets \Call{Construct}{v}$
        \EndIf
    \Else
        \State $h \gets \Call{Construct}{v}$
    \EndIf
    \State \Call{Activate}{$h$}
    \State $A \gets A \cup \{v\}$
\EndIf
\State \Call{Unlock}{$v$}
\State \Call{EnforceResourceLimits}{$A,S,v$}
\State \Return $h$
\end{algorithmic}
\end{algorithm}

\paragraph{Concurrent Exploration.} Multiple agents may request the same destination simultaneously or explore different branches in parallel. To prevent duplicate deployments, both background construction and on-demand activation use per-host locks, ensuring that only one worker can construct or activate a given destination. Requests for different hosts can proceed independently. Background construction and on-demand requests share the available construction capacity, but the controller reserves worker capacity for on-demand requests so that speculative construction does not block unexpected exploration paths. If a requested host is already being constructed in the background, the controller activates it once construction completes rather than initiating a second build.

\paragraph{Host Recycling.} Following activation, the controller enforces its resource limits by determining which hosts should remain active. Hosts that fall outside the active set are paused, isolated from the network, and moved into the standby pool. Unlike destroying and reconstructing a host, recycling preserves its filesystem, network identity, and any state introduced by the adversary. Subsequent requests can therefore resume the existing container, maintaining continuity across visits.

\paragraph{Resource Limits and Eviction.} The standby pool is bounded by both a configurable host limit and available system memory, reserving capacity for active hosts, future on-demand construction, the host system, and network addresses. When the pool reaches capacity, the controller evicts lower-priority hosts: speculatively built hosts that were never visited are evicted first, followed by recycled hosts the adversary has not entered, while previously entered hosts and upcoming prefetch candidates receive higher retention priority (breaking ties by age). Because host identities and configurations are deterministic, evicted hosts can always be reconstructed with their original vulnerabilities and network identity, though adversary-created state inside an evicted container is not preserved; prioritizing previously interacted hosts therefore minimizes inconsistencies on revisits.

\paragraph{Validation.} Across two live validation runs, 91\% and 100\% of requested hosts were already active or available in standby at lookup time, yielding a median agent-visible deployment wait of 2.2\,s (p90 3.7\,s, 35 episodes) and 3.0\,s (p90 4.0\,s, 18 episodes), respectively. A consistency check covering 46 hosts (including 37 activations) observed zero dropped hosts and zero lost onward references, confirming that predictive construction and recycling preserve exploitation paths while bounding instantiated containers.
\end{document}